\documentclass[pra,superscriptaddress,twocolumn,showpacs,preprintnumbers,nofootinbib,amsmath,amssymb,longbibliography]{revtex4-2}

\usepackage[utf8]{inputenc}
\usepackage[normalem]{ulem}
\usepackage{amsmath}

\usepackage{times,txfonts}
\usepackage{nicefrac}
\usepackage{comment} 
\usepackage{xr-hyper}
\usepackage[colorlinks=true,linkcolor=blue,urlcolor=blue,citecolor=magenta,pdfusetitle]{hyperref}
\usepackage{epsfig} 
\usepackage{subfigure}
\usepackage{physics}
\usepackage{bm}
\usepackage{xcolor}
\usepackage{amsmath}

\usepackage[normalem]{ulem}

\def\Tr{{\mathrm{Tr}}}

\def\bra#1{\langle #1 |}
\def\ket#1{| #1 \rangle}

\def\Ord{\mathrm{O}}
\def\Nexc{N_{\mathrm{exc}}}

\newcommand{\beq}{\begin{equation}}
\newcommand{\eeq}{\end{equation}}
\newcommand{\barr}{\begin{eqnarray}}
\newcommand{\earr}{\end{eqnarray}}

\begin{document}

\title{The half-charge rule: stable and extensive ergotropy storage in an array of quantum emitters}

\author{Rosa Lucia Capurso}
\email{r.capurso8@phd.uniba.it}
\affiliation{Dipartimento di Fisica, Universit\`{a} di Bari, I-70126 Bari, Italy}
\affiliation{INFN, Sezione di Bari, I-70125 Bari, Italy}

\author{Giuseppe Magnifico}
\email{giuseppe.magnifico@uniba.it}
\affiliation{Dipartimento di Fisica, Universit\`{a} di Bari, I-70126 Bari, Italy}
\affiliation{INFN, Sezione di Bari, I-70125 Bari, Italy}

\author{Maria Maffei}
\affiliation{Université de Lorraine, CNRS, LPCT, F-54000 Nancy, France}

\author{Davide Rossini}
\affiliation{Dipartimento di Fisica dell'Universit\`{a} di Pisa and INFN, Largo Pontecorvo 3, I-56127 Pisa, Italy}

\author{Paolo Facchi}
\affiliation{Dipartimento di Fisica, Universit\`{a} di Bari, I-70126 Bari, Italy}
\affiliation{INFN, Sezione di Bari, I-70125 Bari, Italy}

\author{Francesco V. Pepe}
\affiliation{Dipartimento di Fisica, Universit\`{a} di Bari, I-70126 Bari, Italy}
\affiliation{INFN, Sezione di Bari, I-70125 Bari, Italy}

\begin{abstract}
A quantum battery must retain stable extractable work. We show that a battery made of waveguide-coupled emitters can store stable ergotropy after collective decay due to relaxation on bound states in the continuum. For factorized initial states, full charging leads to total discharge, while half charging is optimal, with large arrays retaining nearly all their initial energy. Tensor network simulations show that, although propagation delays trap part of the energy in the field, this rule survives for staggered excitation patterns, providing a design principle for long-lived quantum batteries.
\end{abstract}

\maketitle

\textit{Introduction.---} Quantum batteries are systems in which energy can be injected, stored and retrieved on demand, representing a paradigmatic setting to investigate whether genuinely quantum resources can improve energy management at the microscopic scale \cite{PhysRevE.87.042123, RevModPhys.96.031001, Ferraro2026-mx}. Until now, most efforts have focused on the charging stage, where collective effects among cells were shown to produce a superextensive charging power \cite{Binder_2015, PhysRevLett.118.150601, PhysRevLett.120.117702, PhysRevResearch.2.023113}, with first experimental evidence \cite{Quach_2022, PhysRevB.108.L180301, PhysRevA.106.042601, YANG2024102300}. However, a battery must also retain its charge: any realistic device is coupled to an environment, and dissipation generally degrades the stored energy and, more importantly, the ergotropy, namely the maximal work that can be extracted from the battery through cyclic unitary operations \cite{Allahverdyan_2004}. Identifying strategies to stabilize ergotropy against self-discharging is thus a central open problem that has been addressed so far using dark states, external control, and reservoir engineering \cite{PhysRevE.100.032107, PhysRevApplied.14.024092, PhysRevResearch.2.013095, PhysRevA.102.060201}.

Waveguide quantum electrodynamics (wQED), where quantum emitters interact with the propagating modes of a one-dimensional photonic channel \cite{RevModPhys.89.021001, RevModPhys.90.031002, sheremet2023waveguide, Van_Loo2013-dx, Mirhosseini2019-qy, tiranov2023collective, PhysRevLett.117.133603}, offers a natural platform to tackle this problem. Photon-mediated interactions among distant emitters give rise to collective decay, in which superradiant states that rapidly release their energy into the field \cite{PhysRev.93.99, GROSS1982301, PhysRevLett.124.043603, masson2022universality, PhysRevLett.131.033605, PhysRevX.14.011020, PhysRevLett.134.173601} coexist with subradiant states that are protected from emission \cite{PhysRevX.7.031024, Albrecht_2019, PhysRevLett.122.203605, vt2g-x964}. Subradiance has recently been proposed as a means to slow down the spontaneous discharge of a Markovian wQED battery \cite{c4hd-8vfj}. When the emitter spacing is an integer multiple of half the central emission wavelength \cite{Chang_2012, PhysRevA.88.043806, Van_Loo2013-dx, Mirhosseini2019-qy}, the lifetime of subradiant states becomes infinite, as they turn into bound states in the continuum (BICs) \cite{PhysRevA.87.013820, PhysRevA.94.043839, PhysRevA.96.023831, PhysRevA.104.013705, PhysRevLett.122.073601}. In view of their stability and the large number of excitations they can host, BICs are natural candidates for storing energy and ergotropy over long time scales. Their use for this purpose, however, raises at least two issues. First, BICs rely on delicate phase and amplitude relations among their local excitations, which makes them difficult to prepare on demand \cite{PhysRevA.94.043839,PhysRevLett.122.073601,PhysRevA.104.013705,PhysRevResearch.6.023213,magnifico2025non}. Second, since they require a finite separation between the emitters, it is not guaranteed that the storage effect persists as the photon propagation time across the array increases. In this regime, delayed-feedback effects can emerge \cite{PhysRevLett.110.113601, PhysRevLett.116.093601, Guimond_2017, magnifico2025non, papaefstathiou2024efficient, PhysRevX.14.031043, PhysRevResearch.3.023030, capurso_superradiant_2026}, and the ``dark'' BICs turn into bound states of emitter excitations and photons that remain confined within the array \cite{PhysRevA.87.013820, PhysRevA.94.043839, PhysRevA.96.023831, PhysRevA.104.013705, PhysRevLett.122.073601}.

In this work, we address both matters for a quantum battery model consisting of an array of $N$ emitters. To enhance stability, we consider ``mirror'' configurations, where the separation between neighboring emitters is a multiple integer of the wavelength. Instead of attempting to initialize the system in a BIC, we start from a factorized state with $N_{exc}$ excited emitters, that can be prepared by addressing individual emitters with independent external fields. In the Markovian limit, where the dynamics reduces to a total-spin-preserving collective decay, we derive a closed-form expression for the asymptotic ergotropy. We find that a fully charged array rapidly loses all of its energy, whereas asymptotically stable ergotropy is maximal at half charge, $N_{exc} = N/2$, where relaxation on bound states is most relevant. In this case, the fraction of the initial energy that is lost decreases as $N^{-1/2}$, so that the stable ergotropy approaches the full initial charge for large arrays.  We then investigate finite propagation delays using tensor-network simulations based on collision models \cite{PhysRevLett.116.093601, PhysRevResearch.3.023030, magnifico2025non, capurso_superradiant_2026}. Although the delay reduces the stable ergotropy, as part of the energy is trapped in the field between the emitters, and lifts the permutation invariance of the Markovian dynamics, the half-charge rule persists for suitably arranged excitations, with alternating and patterns being the most robust. These results identify half charging as a simple and robust design principle for long-lived quantum batteries, directly applicable to current wQED platforms.

\textit{General aspects.---} We consider $N$ identical two-level emitters, with ground state $\ket{g_j}$, excited state $\ket{e_j}$, and transition frequency $\omega_0$, coupled to a single electromagnetic mode propagating in a one-dimensional waveguide, at the equally spaced positions $x_j = (j - 1)d$, with $j = 1,2,\dots, N$. The free Hamiltonian of the emitters can be expressed as
\begin{equation}\label{eq:H0}
\hat{H}_0 = \hbar\omega_0\left(\hat{S}_z+\frac{N}{2}\right),
\end{equation}
where $\hat{S}_z$ is the third component of the collective spin operator
\begin{equation}\label{eq:total_spin}
\hat{\bm{S}} = \sum_{j=1}^{N}\frac{\hat{\bm{\sigma}}_j}{2},
\end{equation}
with $\hat{\sigma}_{j,z}=|e_j\rangle\langle e_j|-|g_j\rangle\langle g_j|$ measuring the population imbalance of the $j$-th emitter. An isolated emitter decays by emitting a photon into the waveguide at a total rate $\gamma$, equally divided between right- and left-propagating modes, which are characterized by a linear dispersion with group velocity $v_g$ around $\omega_0$. Photons thus take a time $\tau = d/v_g$ to propagate between neighboring emitters, acquiring a phase $k_0d = \omega_0 \tau$, with $k_0=\omega_0/v_g$ the resonant wavenumber. We
denote by 
\begin{equation}
    \eta = \gamma\tau
\end{equation}
the delay expressed in units of the emitter's lifetime.

The emitters constitute the quantum battery, from which work can be extracted by unitary operators on a finite-dimensional space. The waveguide field, instead, acts as the environment. As a figure of merit, we analyze the ergotropy \cite{Allahverdyan_2004} of the reduced state $\hat{\rho}$ of the emitters,
\begin{equation}\label{eq:ergotropy}
\mathcal{E}_N(\hat{\rho}) = \mathrm{Tr}\bigl[\hat{H}_0\,\hat{\rho}\bigr]
- \min_{\hat{U}} \mathrm{Tr}\bigl[\hat{H}_0\,\hat{U}\hat{\rho}\,\hat{U}^{\dagger}\bigr],
\end{equation}
representing the maximum useful energy that can be extracted by unitary operations on the battery. In the following, we will analyze the time evolution of ergotropy as the emitters, prepared in a factorized state, relax through photon emission into the waveguide, initially in its vacuum state.

\textit{Markovian dynamics.---} When $N\eta\ll 1$, the photon propagation time
across the array is negligible with respect to the emitter lifetime, and the
field can be adiabatically eliminated (see Appendix~\ref{appendix:Markov}). In
general, the resulting dynamics involves single-emitter spin operators
separately, since it is sensitive to the emitter positions. For definiteness, we focus on the case where the emitter spacing satisfies
\begin{equation}\label{eq:mirrorconf}
    k_0 d =\omega_0\tau = 2\pi \ell, \quad \text{with } \ell \in \mathbb{N} ,
\end{equation}
known as ``mirror configuration''~\cite{Chang_2012} where the GKLS equation for the emitter density matrix in the interaction representation reads
\begin{equation}
\label{eq:ME_Dicke}
  \dot{\hat\rho}(t)= \gamma \Bigl( \hat S\hat\rho \hat S^\dagger -\frac{1}{2}\{\hat S^\dagger\hat S,\hat\rho\}\Bigr)\,,
\end{equation}
with $\hat{S}=\hat{S}_x-i \hat{S}_y$ and $\hat{S}^{\dagger}$ the lowering and raising operators, respectively, of the collective spin operator and $\hat{\bm{S}}$ defined in \eqref{eq:total_spin}. Hence, all relevant properties of Markovian dynamics in a mirror configuration depend only on the collective spin. Remarkably, the case of a half-integer $\ell$ is conceptually and phenomenologically similar but involves slight formal complications. Although the expression \eqref{eq:ME_Dicke} is formally identical to the Dicke model~\cite{PhysRev.93.99}, the physical context is very different: instead of referring to a set of emitters with relative distances much smaller than the emission wavelength, the dynamics \eqref{eq:ME_Dicke} describes a linear array with specific (finite) values of the spacing between neighboring emitters. It is worth noticing that the same effect cannot be realized in free space.

\begin{figure}
    \centering
    \includegraphics[width=0.48\textwidth]{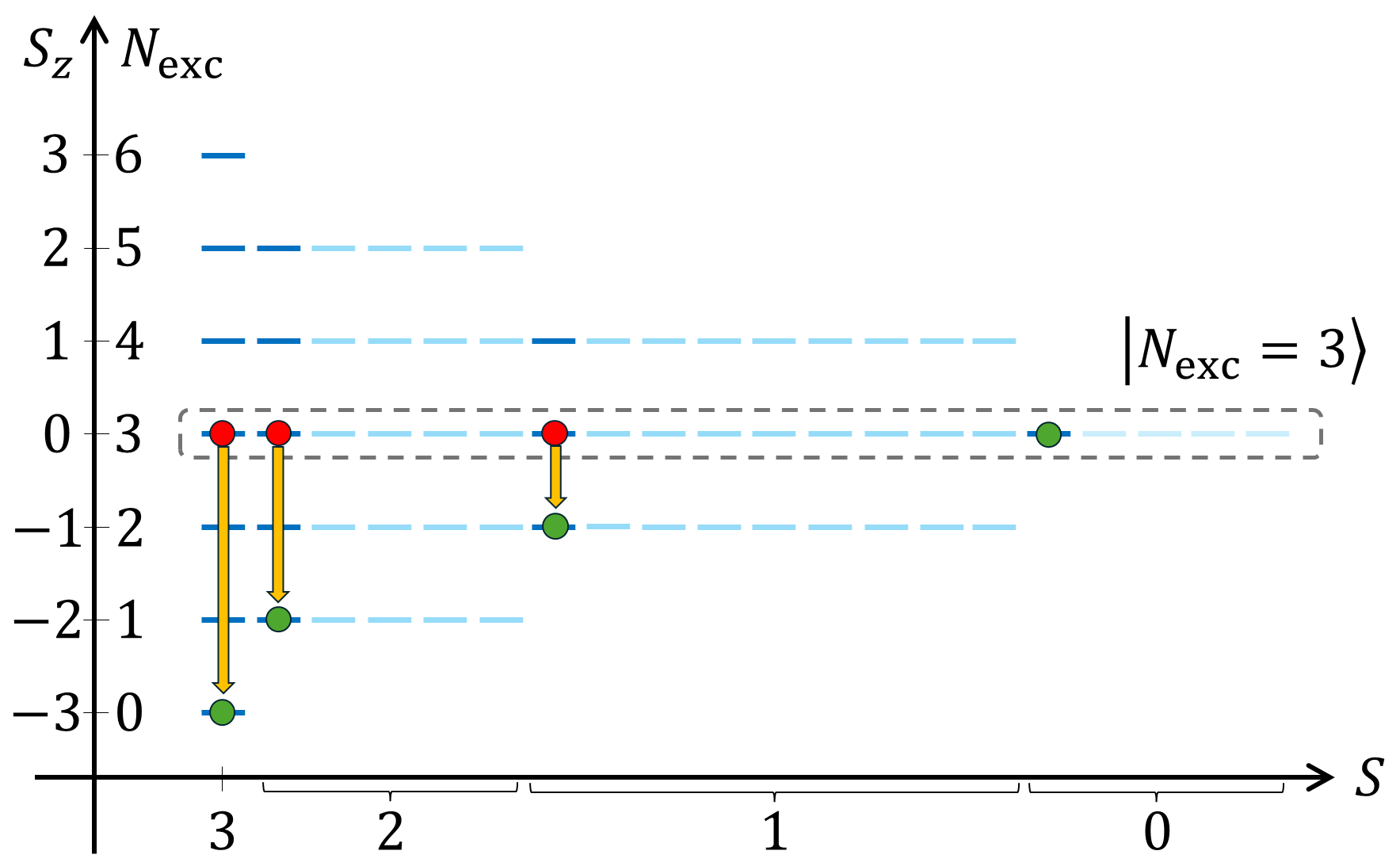}
    \caption{Representation of the dynamics of a factorized initial state with $\Nexc=3$ excitation in a system of $N=6$ emitters. The combination of $6$ spins generates one multiplet with $S=3$, five orthogonal multiplets with $S=2$, nine orthogonal triplets and five orthogonal singlets. The initial state can be decomposed in a direct sum involving $S\in\{0,1,2,3\}$. The only process allowed by the dynamics \eqref{eq:ME_Dicke} is ``vertical'' decay of the unstable components (red circles) towards the stable states with $S_z=-S$ (green circles), while ``horizontal'' transitions to orthogonal multiplets (in light blue) are forbidden. The singlet component remains unaffected by decay.}
    \label{fig:multiplets}
\end{figure}

In a mirror configuration, it is convenient considering the decomposition of the Hilbert space of $N$ emitters (taking $N$ even for simplicity) into the direct sum
\begin{equation}\label{eq:Hdirect}
    \mathcal{H}_N = \bigoplus_{S=0}^{N/2} \bigoplus_{S_z=-S}^{S} \mathcal{H}^{(S,S_z)} ,
\end{equation}
where $\mathcal{H}^{(S,S_z)}$ are the eigenspaces of $\hat{\bm{S}}^2$ and $\hat{S}_z$ with eigenvalues $S(S+1)$ and $S_z$, respectively, whose dimensions are equal to
\begin{equation}
    d_N (S) = \frac{(1+2S)\, N!}{\left( \frac{N}{2}- S \right)! \left( \frac{N}{2}- S + 1 \right)!} ,
    \label{eq:dNS-def}
\end{equation}
regardless of $S_z$, and correspond to the number of possible orthogonal spin-$S$ multiplets. Let us consider an arbitrary ``computational-basis'' state 
\begin{equation}\label{eq:CBstate}
    \ket{\Nexc} = \Biggl( \prod_{j\in \mathrm{P}\{1,2,\dots,\Nexc\}} \sigma_j^{\dagger} \Biggr) \ket{g_1}\otimes\ket{g_2}\otimes\dots\otimes\ket{g_N} ,
\end{equation}
where $\mathrm{P}$ is a permutation and $\sigma_j^{\dagger}=\ket{e_j}\bra{g_j}$. This is a factorized eigenstate of $\hat{S}_z$ with $\Nexc$ spins up (namely, excited emitters), hence an eigenstate of $\hat{H}_0$ with energy $\hbar\omega_0\Nexc$. States in this class can be efficiently prepared, as they only require external field pulses that individually address part of the emitters. The state \eqref{eq:CBstate} has components in all Hilbert spaces $\mathcal{H}^{(S,\Nexc-N/2)}$ with $S\geq |N/2-\Nexc|$, 
\begin{equation}\label{eq:decomp}
    \ket{\Nexc} = \left( \begin{matrix}
        N \\ \Nexc
    \end{matrix} \right)^{-\frac{1}{2}} \sum_{S=|N/2-\Nexc|}^{N/2} \sqrt{ d_N(S)} \, \ket{\Psi^{(S,\Nexc)}} ,
\end{equation}
with $\ket{\Psi^{(S,\Nexc)}} \in \mathcal{H}^{(S,\Nexc-N/2)}$, are determined in the Appendix~\ref{appendix:eval_markovian_results}. The cases where only a single term appears in the direct-sum decomposition are $\Nexc=0$ and $N_{exc}=N$, both corresponding to states belonging to the highest-spin multiplet $S=N/2$. On the opposite side, the case where half of the emitters are excited involves multiplets with all possible $S$, including a singlet component $(S=0)$, which is decoupled from the dissipative dynamics described by Eq.~\eqref{eq:ME_Dicke}.

In a mirror configuration \eqref{eq:mirrorconf}, the only process that an initial state $\ket{\Nexc}$ undergoes through the dynamics \eqref{eq:ME_Dicke} is spin-preserving decay: each component $\ket{\Psi^{(S,\Nexc)}}$ in Eq.~\eqref{eq:decomp} decays towards a state $\ket{\Phi_0^{(S)}}$ characterized by $S_z=-S$ with the emission of $N_{exc}-N/2+S$ photons, as shown in Fig.~\ref{fig:multiplets} in the case $N=6$ and $\Nexc=3$. The asymptotic density matrix thus reads
\begin{equation}\label{eq:rho_inf}
    \hat{\rho}_{\infty}(\Nexc) = \left( \begin{matrix}
        N \\ \Nexc
    \end{matrix} \right)^{-1} \sum_{S=|N/2-\Nexc|}^{N/2} d_N(S) \, \ket{\Phi_0^{(S)}} \bra{\Phi_0^{(S)}} ,
\end{equation}
where, since no coherent transition towards orthogonal states with the same $S_z$ can occur, the multiplicity of terms is the same as in Eq.~\eqref{eq:decomp}. Referring to the representation in Fig.~\ref{fig:multiplets}, no ``horizontal'' transition is allowed. As shown in the Appendix~\ref{appendix:eval_markovian_results}, an evaluation of asymptotic ergotropy, expressed in units of $\hbar\omega_0$, yields
\begin{align}
\label{eq:ergotropy_Markovian}
\mathcal{E}_N^\infty(N_{\rm exc})
= & \, m(N_{\rm exc})-1
\nonumber\\
&-\binom{N}{N_{\rm exc}}^{-1}\biggl[
\sum_{r=0}^{m(N_{\rm exc})-1}\binom{N}{r}
-\max_{
\frac{N}{2}-m(\Nexc)\leq S\leq \frac{N}{2}}
d_N(S)
\biggr],
\end{align}
where
\begin{equation}\label{eq:mNexc}
    m(\Nexc) = \frac{N}{2} - \left| \frac{N}{2} - \Nexc \right| .
\end{equation}
First, we observe that the asymptotic ergotropy is symmetric around $N_{\rm exc}=N/2$, since it depends on $N_{\rm exc}$ only through $|N/2-N_{\rm exc}|$. Moreover, as proven in Appendix~\ref{appendix:eval_markovian_results}, it is strictly increasing for $0\leq N_{\rm exc}\leq N/2$, except for the case $N=2$, where it identically vanishes.
Hence, the initial ``half-charge'' case $\Nexc=N/2$ represents the case of maximal stable ergotropy storage for all $N$. 
The key to this result is the increasing weight of
low-spin sectors in the initial-state decomposition
as $N_{\rm exc}$ approaches $N/2$. These sectors
contain non-decaying states that can store a large
number of excitations, reaching the maximum value
$N/2$ in the spin-singlet sector.
Exceeding $N/2$ does not provide any advantage in terms of ergotropy storage, since the multiplets involved contain the same stable states as in the case $N-\Nexc$. As an extreme case, trying to store $N$ excitation in the system leads to an initial state belonging to the totally symmetric multiplet with $S=N/2$, leading to a complete dissipation of the initial energy at long times.

At small $N$, the expression \eqref{eq:ergotropy_Markovian} yields the following non-trivial results:
\begin{align}
    \mathcal{E}_4^{\infty}(1) & = \frac{1}{2}, \,\, \mathcal{E}_4^{\infty}(2) = \frac{2}{3} , \label{eq:erg_values4} \\ 
    \mathcal{E}_6^{\infty}(1) &  = \frac{2}{3}, \,\, \mathcal{E}_6^{\infty}(2) = \frac{17}{15},  \,\, \mathcal{E}_6^{\infty}(3) = \frac{27}{20} , \label{eq:erg_values6} \\
    \mathcal{E}_8^{\infty}(1) &  = \frac{3}{4}, \,\, \mathcal{E}_8^{\infty}(2) = \frac{39}{28},  \,\, \mathcal{E}_8^{\infty}(3) = \frac{103}{56}, \,\, \mathcal{E}_8^{\infty}(4) = \frac{29}{14} . \label{eq:erg_values8}
\end{align}
The increasing behavior of the half-charge ergotropy $\mathcal{E}_N^{\infty}(N/2)$ is captured by the asymptotic form
\begin{equation}\label{eq:erg_valuesN}
    \mathcal{E}_N^{\infty}\Bigl(\frac{N}{2}\Bigr) \sim
    \frac{N}{2} \left( 1 - \sqrt{\frac{\pi}{2N}} - \frac{1}{N} \right) .
\end{equation}
The result also shows how the large-time stable ergotropy that can be stored in the emitter system tends to approach the initial energy by increasing $N$, mostly due to the increasing abundance of BICs in the initial-state decomposition.

Although half-charge represents the case where the maximum \textit{absolute} stable ergotropy can be stored in the system, it is still characterized by $\Ord(N^{-1/2})$ relative losses with respect to the initial charge. Indeed, in the Markovian regime, 
as proven in Appendix~\ref{appendix:eval_markovian_results},
the relative loss of initial charge is minimal in the $\Nexc=1$ case, where
\begin{equation}
    \mathcal{E}_{N}^{\infty}(1) = 1 - \frac{2}{N} ,
    \label{eq:EN(1)}
\end{equation}
with an even faster decrease of losses with increasing number of emitters. In the following, we will show how, with increasing photon propagation time, this hierarchy tends to revert in favor of states with more than one initial excitation.

\textit{Delay-induced non-Markovianity.---}
The master equation in Eq.\eqref{eq:ME_Dicke} relies on the Born-Markov approximation, which requires $N \eta \ll 1$. When this condition is violated, photon-mediated interactions between emitters become delayed, and the reduced dynamics of the array acquires feedback and memory effects. The dimensionless parameter $\eta$ thus quantifies the strength of these delay-induced non-Markovian effects.

Beyond the limit $\eta\to 0$, the field cannot be adiabatically eliminated, and it is necessary to account for the dynamics of the composite emitter-field system. In the interaction picture with respect to $\hat{H}_0 + \hat{H}_f$, with
$\hat{H}_f = \hbar \sum_{D} \int d\omega\, \omega\, \hat{a}_D^\dagger(\omega)\hat{a}_D(\omega)$
the free Hamiltonian of the right- ($D=R$) and left-propagating ($D=L$) field modes, the emitter-field coupling Hamiltonian reads
\begin{equation}\label{eq:V_continuousTime}
    \hat{H}_I^{\mathrm{int}}(t) = \hbar \sqrt{\frac{\gamma}{2}} \sum_{j=1}^{N} \hat{\sigma}_j \left[ e^{-i\phi_j}\, \hat{b}_R^\dagger(t-\tau_j) + e^{i\phi_j}\, \hat{b}_L^\dagger(t+\tau_j) \right] + \mathrm{H.c.},
\end{equation}
where $\hat{\sigma}_j = |g_j\rangle\langle e_j|$ is the lowering operator of the $j$-th emitter, $\tau_j= (j-1)\tau$ is the propagation time from the first emitter to the $j$-th one, and $\phi_j =\omega_0 \tau_{j}=k_0d(j-1)$ is the corresponding phase. In Eq.~\eqref{eq:V_continuousTime}, the operators
\begin{equation} \label{eq:noise_operators}
   \hat b_{D}(t)= \frac{1}{\sqrt{2\pi}}\int d\omega\, \hat a_{D}(\omega)e^{-i(\omega-\omega_0)t}  
\end{equation}
are the quantum noise operators~\cite{gardiner2004quantum}, satisfying the canonical commutation relations $[\hat b_{D}(t),\hat b^{\dagger}_{D'}(t')]=\delta_{D,D'}\delta(t-t')$ with $D,D'\in\lbrace R,L\rbrace$.

\begin{figure*}[t!]
    \centering
    \includegraphics[width=0.99\linewidth]{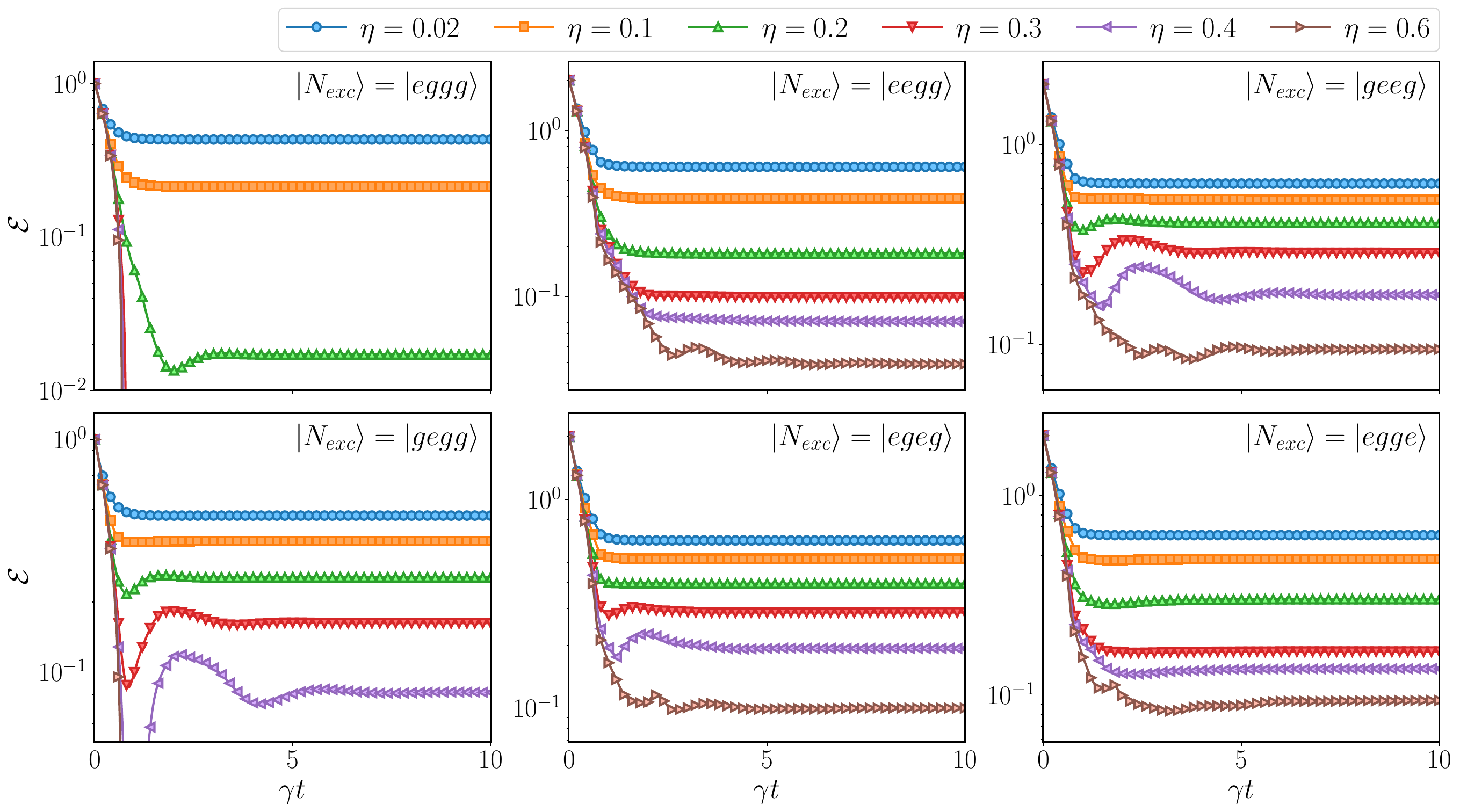}
    \caption{Time evolution of the ergotropy stored in an array of $N=4$ emitters, coupled to an infinite waveguide, starting from a state $|\Nexc\rangle\otimes\ket{\mathrm{vac}}$, where the emitters are initialized in a state with $\Nexc$ local excitations and the waveguide field mode starts in the vacuum. The evolution is reported for different values of the dimensionless delay parameter $\eta=\gamma\tau$, where $\gamma$ is the decay rate of an isolated emitter and $\tau$ is the photon propagation time between neighboring emitters. At $\gamma\tau=10$, the curves have practically reached an asymptotic value $\mathcal{E}^{\infty}$, which is nonvanishing in almost every case, except for $\ket{\Nexc}=\ket{eggg}$ with $\eta\geq 0.3$, and $\ket{\Nexc}=\ket{gegg}$ with $\eta=0.6$, where ergotropy rapidly drops to zero.}
    \label{fig:ergotropy_panel_4}
\end{figure*}

To address the dynamics for the global emitter-field system, we adopt a collision model approach~\cite{gardiner2004quantum,Ciccarello_2017,CICCARELLO20221,Maffei2022,Maffei2024}, in which evolution is coarse-grained by setting a time step $\Delta t \ll \gamma^{-1}$, chosen such that $\tau/\Delta t \in \mathbb{N}$ for convenience. 
Discretization allows for simulating the time evolution of the joint emitter-field system by employing Tensor Network (TN) methods. Indeed, the state of the entire system can be modeled as a proper Matrix Product State (MPS) with specific MPS sites encoding the emitters, whereas all the other ones represent the photonic collision units (see Appendix~\ref{appendix:MPS})~\cite{PhysRevLett.116.093601, PhysRevResearch.3.023030, lp1b-yswm, magnifico2025non, capurso_superradiant_2026}. Since in our framework the emitter array is initialized in a computational basis state of Eq.~\eqref{eq:CBstate} and the waveguide is initially empty, evolution starts from a separable state: 
\begin{equation}\label{eq:initial_state}
    \ket{\Psi(0)}=|\Nexc\rangle \otimes|{\rm vac}\rangle .
\end{equation}
Therefore, it can be represented directly within the MPS by encoding, at each node, the state of the two emitters or an empty photonic mode, with the initial bond dimension fixed to $\chi_{0}=1$. The initial state is evolved by iteratively applying a discrete dynamical map, following the gate-based algorithm described in Ref.~\cite{capurso_superradiant_2026}. We set $\gamma\Delta t = 0.02$ and evolve the system up to a final time $t_f = 10/\gamma$, which is long enough to study the asymptotic behavior of the emitters. At each discrete time $t_n=n\Delta t$, we trace out the photonic degrees of freedom from the evolved MPS state to obtain the reduced density matrix $\hat{\rho}(t_n)$ of the emitter system and evaluate its ergotropy $\mathcal{E}(\hat{\rho})$. Convergence with respect to the maximal bond dimensions is discussed in Appendix~\ref{Appendix:MPS_simulations}, along with further details of the dynamical map structure, the simulation and the ergotropy computation.

\begin{figure}[t]
    \centering
    \includegraphics[width=0.48\textwidth]{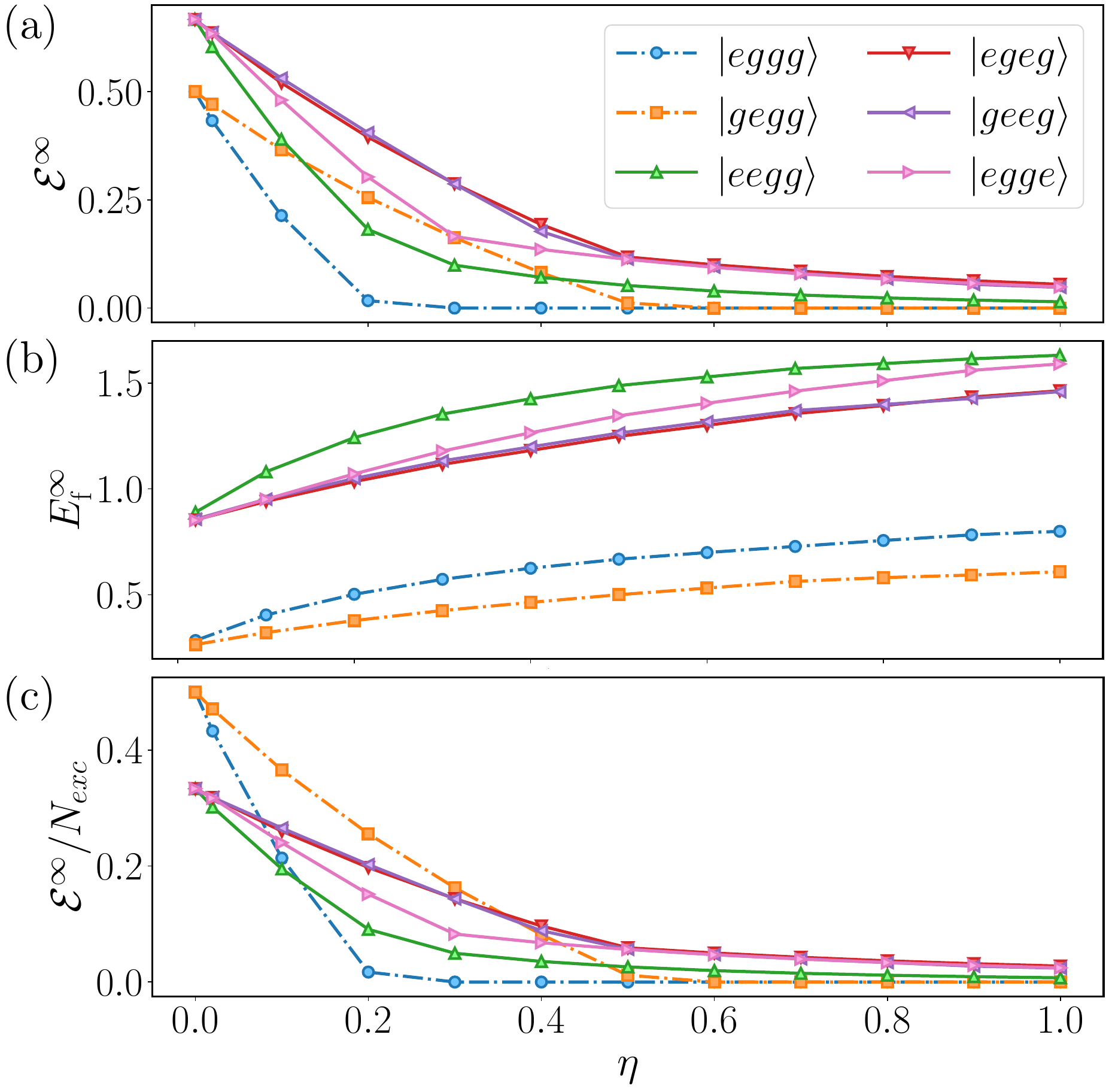}
    \caption{Ergotropy as a function of the photon propagation delay in an array of $N=4$ emitters. Panel (a): Asymptotic value of the ergotropy stored in the array as a function of the $\eta=\gamma\tau$. Each curve corresponds to the a different initial state, as reported in the inset, with the field always starting in the vacuum. The asymptotic ergotropy is evaluated at time $t=10\gamma^{-1}$. Panel (b): Asymptotic value of the electromagnetic field energy, for the same set of initial states. Panel (c): Asymptotic ergotropy per number $\Nexc$ of initial excitations: while this quantity is larger for one-excitation initial states at small $\eta$, the hierarchy reverts in favor of two-excitation states when the delay increases.}
    \label{fig:asymp_erg_4}
\end{figure}

\begin{figure}[t]
    \centering
    \includegraphics[width=0.48\textwidth]{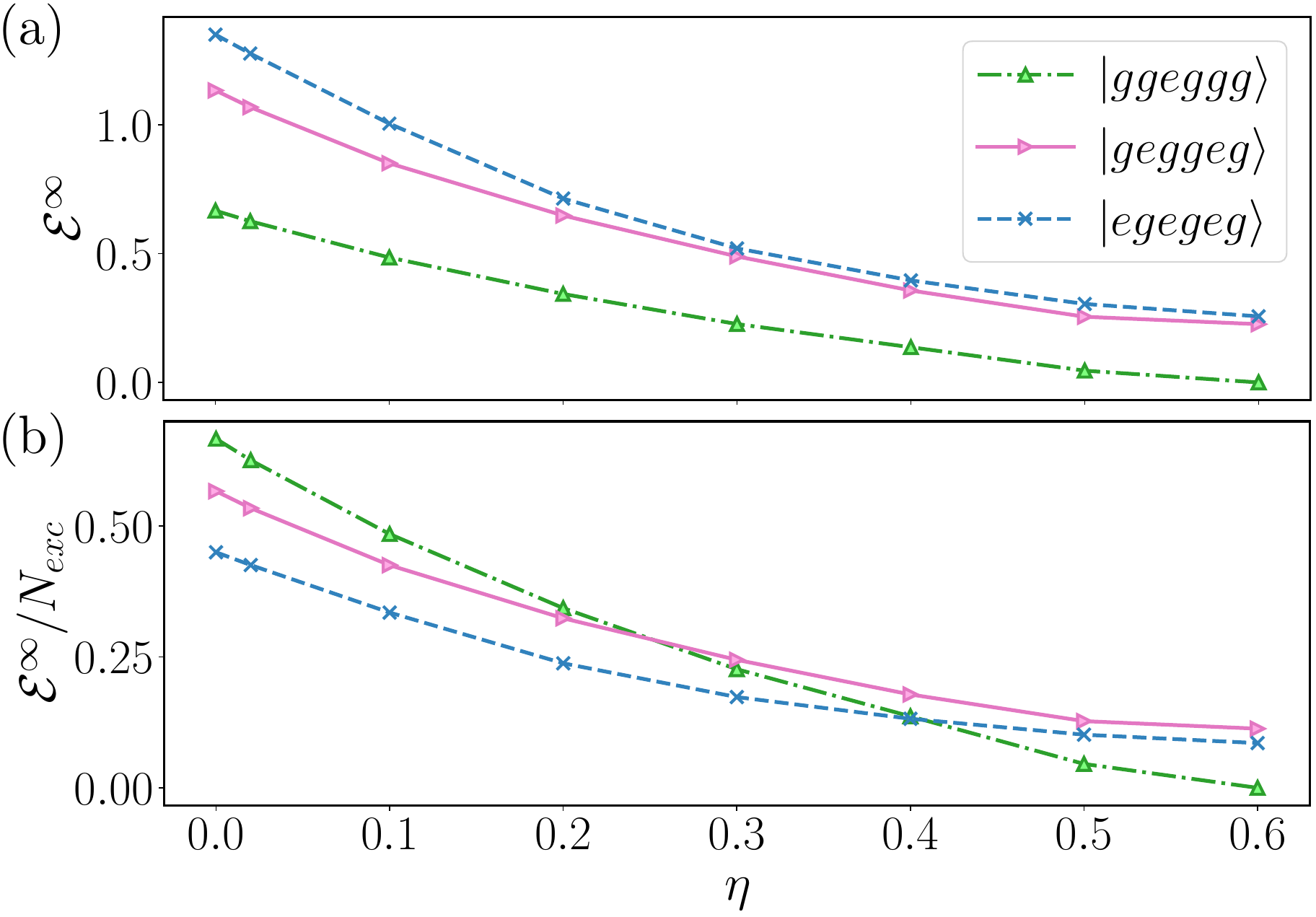}
    
    \caption{Absolute [panel (a)] and relative [panel (b)] asymptotic ergotropy as a function of $\eta=\gamma\tau$ for an array of $N=6$ emitters, initialized in the states reported in the legend of panel (a). The chosen initial states tend to maximize asymptotic ergotropy for $\Nexc=1,2,3$ initial excitations, respectively, in the considered range of $\eta$. The asymptotic ergotropy is evaluated at $t=10\gamma^{-1}$. While the hierarchy among the three states in terms of $\mathcal{E}^{\infty}$ is kept in the whole range of $\eta$, the relative ergotropy $\mathcal{E}^{\infty}/\Nexc$ becomes more favorable for the state evolved from $\ket{geggeg}$ for $\eta\geq 0.3$.}
    \label{fig:asymp_erg_6}
\end{figure}

In order to study ergotropy storage in the presence of non-Markovian effects, extensive simulations were carried out, varying the delay parameter $\eta=\gamma\tau$, while keeping the accumulated phase $\phi_j$ fixed at integer multiples of $2\pi$ to ensure mirror configuration of Eq.~\eqref{eq:mirrorconf}. We consider an even number of emitters $N$ and vary the initial battery state of Eq.~\eqref{eq:CBstate}, restricting our analysis to values of $\Nexc$ that range from $1$ to $N/2$, in order to avoid the dissipation entailed by involving sectors where there is no BIC.

We first consider a four-emitter quantum battery and explore all possible initial configurations that are distinct up to reflection with respect to the center of the array: $|eggg\rangle$ and
$|gegg\rangle$ in the single-excitation sector; and $|eegg\rangle$, $|egeg\rangle$,
$|geeg\rangle$ and $|egge\rangle$ in the half-charge sector $N_{\mathrm{exc}}=2$.
The time evolution of the ergotropy $\mathcal{E}(\hat{\rho}(t))$ is shown in Fig.~\ref{fig:ergotropy_panel_4} for different values of $\eta$. The results show that ergotropy, after an initial decrease due to radiation into the waveguide, tends to reach a stable plateau, whose value depends on both $\eta$ and the initial state. Remarkably, the asymptotic ergotropy remains appreciably non-vanishing for most initial configurations, especially in the regime of small and intermediate $\eta$. For large $\eta$, ergotropy exhibits a non-monotonic behavior in the initial transient, reflecting non-Markovian effects due to delayed reabsorption of previously emitted photons. In all cases, the stable plateau is reached well before the final simulation time.

The asymptotic values $\mathcal{E}^\infty$ of ergotropy are shown in Fig.~\ref{fig:asymp_erg_4}(a) for all the initial states that we considered. In the limit
$\eta\to0$, numerical results approach the analytical values \eqref{eq:erg_values4}, which depend
only on $N_{\mathrm{exc}}$ due to the permutation invariance of
Markovian dynamics. A finite delay lifts this degeneracy, and $\mathcal{E}^\infty$ decreases with $\eta$ at a rate that depends on the arrangement of the initial excitations. This decrease reflects the fact that, at a finite delay, the system can evolve towards BICs in which part of the energy is stored in photons trapped inside the array \cite{PhysRevLett.122.073601,PhysRevA.94.043839,PhysRevA.104.013705,PhysRevA.103.033704,magnifico2025non}, and is therefore not accessible by applying unitary operations on the emitters. This interpretation is confirmed by the behavior of the asymptotic field energy $E_{\mathrm{f}}^{\infty}$, increasing with
$\eta$ for every initial state, as shown in Fig.~\ref{fig:asymp_erg_4}(b).

As observed in Fig.~\ref{fig:asymp_erg_4}(a), in both the $\Nexc=1$ and the $\Nexc=2$ sectors, delay is particularly detrimental to storage of asymptotic ergotropy when initial excitations cluster at the edge of the array. 
In contrast, half-charged initial states in which excitations are staggered ($|egeg\rangle$) or close to the center of symmetry ($|geeg\rangle$) are the most robust, producing the largest asymptotic ergotropy for every $\eta$. Furthermore, considering the \textit{relative} asymptotic ergotropy in Fig.~\ref{fig:asymp_erg_4}(c), namely the ergotropy per initial number of excitations, we find that, consistently with the exact results in the Markovian limit, this quantity is maximized by states with $\Nexc=1$ for small values of $\eta$. However, as delay-induced non-Markovian effects become more relevant, half-charge configurations are found not only to yield the largest asymptotic ergotropy, but also to minimize the relative loss with respect to the initial charge. These findings show that, due to the particular dynamics of the system, the quantum battery model considered in this work enables efficient storage of usable energy in a significantly stable way, even in the presence of non-Markovian effects. In addition, half-charge initial configurations appear to be the most effective in achieving stable ergotropy storage.

We extend the previous analysis by considering a \textit{larger} battery, consisting of an array of $6$ emitters. Figure~\ref{fig:asymp_erg_6}(a) shows the behavior of the asymptotic ergotropy $\mathcal{E}^{\infty}_6(\hat{\rho})$ corresponding to the most effective initial states in terms of ergotropy storage for each $\Nexc\leq N/2$, namely $|ggeggg\rangle$ for $\Nexc=1$, $|geggeg\rangle$ for $\Nexc=2$, and $|egegeg\rangle$ for $\Nexc=3$. The results for all distinguishable initial states are reported in Appendix~\ref{appendix:additional_data}. The half-charge configuration, expected to store the largest stable ergotropy for $\eta\to 0$ [see Eq.~\eqref{eq:erg_values6}, actually retains this property over the entire range of $\eta$, confirming the half-charge rule for a larger array. Moreover, as in the case $N=4$, the initial state with staggered excitations emerges as the one that maximizes asymptotic ergotropy in the $\Nexc=N/2$ sector. It is worth remarking that relative ergotropy losses are minimized by the optimal configurations with $\Nexc=1$ for small $\eta$ (including $\eta\to 0$, as previously discussed) and with $\Nexc=2$ for larger values, as shown in Fig.~\ref{fig:asymp_erg_6}(b).

\begin{figure}[t]
    \centering
    \includegraphics[width=0.48\textwidth]{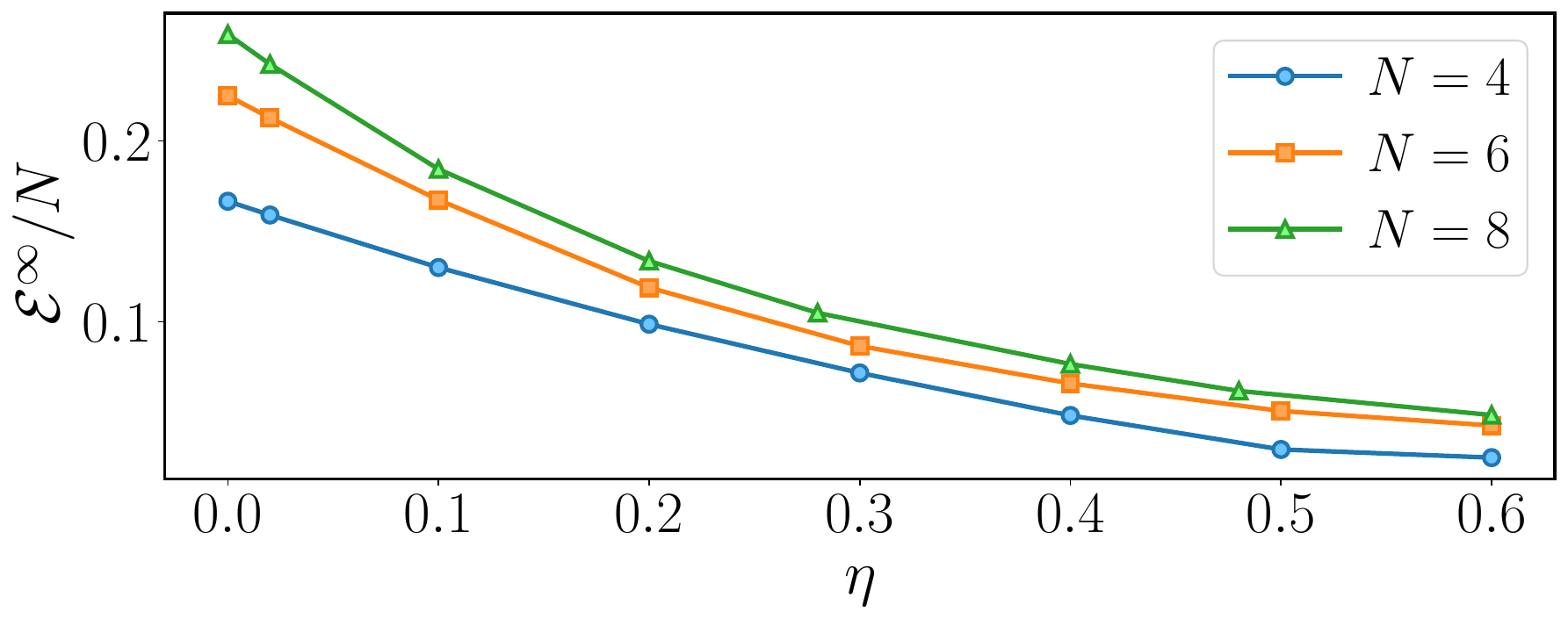}
    \caption{Specific asymptotic ergotropy stored in a $N$-emitter array, coupled to an infinite waveguide, as a function of the non-Markovian parameter $\eta$, for different battery sizes $N$. The battery is initialized in the \textit{alternating excitation state}, namely $|egeg\rangle$, $|egegeg\rangle$ and $|egegegeg\rangle$ for $N=4,6$ and $8$, respectively. The asymptotic ergotropy is evaluated at a time $t=10\gamma^{-1}$ of the evolution. }
    \label{fig:asymp_erg_comparison}
\end{figure}

Finally, we investigate how stable ergotropy storage scales with the size of the array, comparing cases $N=4,6,8$ and taking as a reference the staggered half-charged initial state, which has already emerged as optimal for $N=4$ and $N=6$. The results in Fig.~\ref{fig:asymp_erg_comparison} demonstrate that, for similar initial excitation patterns, not only is the asymptotic ergotropy extensive in battery size, but there is also a significant enhancement of the specific ergotropy $\mathcal{E}^{\infty}/N$ in the considered range of $\eta$. 
This finding generalizes for the considered values of $N$ the analytic result obtained in the Markovian regime, where, as shown by Eq.~\eqref{eq:erg_valuesN}, the specific ergotropy increases towards $1/2$ as the number of emitters grows.

\textit{Conclusions and outlook.---} We have shown that an array of quantum emitters coupled to a waveguide in a mirror configuration retains a finite amount of ergotropy after its collective decay, due to the existence of a variety of BICs with a number of excitations ranging from $1$ to $N/2$. For factorized initial states, which require only local preparation of the emitters, the asymptotic ergotropy is determined by the overlap of the initial state with the non-decaying sectors of the collective spin, rather than by the injected energy: a fully charged array discharges completely, whereas an initial half-charged state is optimal and, for large arrays, retains almost all of the initial energy. Tensor network simulations show that such a picture survives the non-Markovian effects induced by photon propagation delay. Although part of the energy is then trapped in the field between the emitters and does not contribute to the emitter ergotropy, half-charged states with staggered initial excitation patterns remain the most effective, providing the largest amount of asymptotic storage. Our findings can be tested in state-of-the-art wQED platforms, such as superconducting qubits coupled to transmission lines, where the mirror configuration has been realized~\cite{Mirhosseini2019-qy} and slow-light waveguides give access to sizable delays~\cite{PhysRevX.11.041043} and can lead to the definition of a general strategy to store stable and extensive utilizable energy. Natural extensions of this work include the effect of imperfections, such as photonic losses and deviations from the mirror condition, and the design of protocols to convert the energy trapped in the BIC field.

\textit{Acknowledgments.---} We acknowledge support from INFN through the project ``QUANTUM'' and from the Italian funding within the ``Budget MUR - Dipartimenti di Eccellenza 2023–2027'' - Quantum
Sensing and Modelling for One-Health (QuaSiModO). We acknowledge support from Projects PN-RIC Q-SUD (Q-SUD B99H26000380007) and PN-RIC QUANTAS (SYN-ERGIA B99H26000410007). PF acknowledges support
from the Italian National Group of Mathematical Physics (GNFM-INdAM). GM acknowledges support from INFN through the project ``NPQCD''. PF and FVP acknowledge support from MUR project PRIN 20227JZKWP ``Emerging gauge theories: critical properties and quantum dynamics''. We acknowledge computational resources provided by the University of Bari and the INFN cluster ReCaS~\cite{ReCaS}.

\appendix

\section{Master equation}\label{appendix:Markov}

When the timescale of the emitter-photon coupling is much longer than the photon propagation time across the entire array ($\eta \ll 1/N$), the light-mediated interactions between emitters can be effectively considered as instantaneous. In this regime, the field degrees of freedom can be adiabatically eliminated by using the Born-Markov approximation, which results in a master equation determining the dynamics of the emitters density operator $\hat \rho(t)$. In the interaction representation, the master equation reads~\cite{Carmichael1999,Breuer2007,sheremet2023waveguide}
\begin{equation}\label{eq:ME_linbl}
  \dot{\hat\rho}(t)=-i[\hat H_S,\hat\rho(t)]+ \sum_{ij}\Gamma_{ij}\left(2 \hat \sigma_j\hat\rho \hat\sigma_i^\dagger -\{\hat\sigma_i^\dagger\hat\sigma_j,\hat\rho\}\right)\,,
  \end{equation}
where 
\begin{equation}\label{eq:Hcoh}
    \hat{H}_{S} = \frac{\gamma}{2} \sum_{i,j} \sin{\left(k_0 |x_i - x_j|\right)} \, \hat{\sigma}_{i}^{\dagger} \hat{\sigma}_{j},
\end{equation}
describes the coherent collective emitter dynamics, with $k_0 = \omega_0 / v_{\rm g}$ being the resonant wavenumber, while the Kossakowski matrix,
\begin{equation}\label{eq:diss_matrix}
    \Gamma_{ij} = \frac{\gamma}{2} \cos(k_0 |x_i - x_j|),
\end{equation}
encodes the collective dissipative effects, with the off-diagonal elements due to the interference between photons propagating from different emitters.
This matrix has only two nonzero (positive) eigenvalues,  associated to  two collective jump operators
\begin{equation}
    \hat E_{R(L)}=i\sqrt{\frac{\gamma}{2}}\sum_{j} e^{\pm ik_0x_j}\hat\sigma_j,
\end{equation}
which correspond to the emission of radiation into the left- and right-propagating modes~\cite{PhysRevA.88.043806,Caneva_2015}.

In the mirror configuration, i.e., $k_0 d = \omega_0 \tau = 2 \pi \ell$ with $ \ell \in \mathbb{N}$, $\sin{(k_0 |x_i - x_j|)} = 0$ and $\cos{ (k_0 |x_i - x_j| )}=1$ for all pairs, so that $\hat{H}_s = 0$ and $\Gamma_{ij} = \gamma/2$. Eq. ~\eqref{eq:ME_linbl} then reduces to Eq.~\eqref{eq:ME_Dicke} of the main text, with $\hat{S} = \sum_j \hat{\sigma}_j$.

\section{Evaluation of results in the Markovian regime}\label{appendix:eval_markovian_results}

The compatibility $[\hat{\bm{S}}^2,\hat{S}_z]=0$ between the squared collective spin and its third component motivates the decomposition of the emitters' Hilbert space in the form \eqref{eq:Hdirect}, and the corresponding resolution of the identity
\begin{equation}
    \openone = \sum_{S=0}^{N/2} \sum_{S_z = -S}^{S} P_{(S,S_z)} ,
\end{equation}
where $P^{(S,S_z)}$ are the orthogonal projections on the eigenspaces of $\hat{\bm{S}}^2$ and $\hat{S}_z$. In the main text, we consider the system initialized in the state $\ket{\Nexc}\otimes\ket{0}_{\mathrm{f}}$, where $\ket{\Nexc}$ is a factorized eigenstate of $\hat{S}_z$, satisfying
\begin{equation}\label{eq:Sz_eig}
    \hat{S}_z \ket{\Nexc} = \left( \Nexc - \frac{N}{2} \right) \ket{\Nexc} ,
\end{equation}
and $\ket{0}_{\mathrm{f}}$ is the field vacuum. The property \eqref{eq:Sz_eig} selects the possible components that appear in the direct sum decomposition of the initial state of the emitters:
\begin{equation}
    \ket{\Nexc} = \sum_{S=|N/2-\Nexc|}^{N/2} P_{S,\Nexc-N/2} \ket{\Nexc} .
\end{equation}
At this point, one can consider an orthonormal basis $\{\ket{\Psi_{\ell}^{(S,\Nexc)}}\}_{1\leq\ell\leq d_N(S)}$ of $\mathcal{H}^{(S,\Nexc-N/2)}$ to expand the projected vectors into
\begin{equation}
    P_{S,\Nexc-N/2} \ket{\Nexc} = \sum_{\ell=1}^{d_N(S)} \ket{\Psi_{\ell}^{(S,\Nexc)}} \langle \Psi_{\ell}^{(S,\Nexc)} \ket{\Nexc} .
\end{equation}
Since the collective spin is invariant with respect to exchanges of any spin pair, both $\hat{\bm{S}}^2$ and $\hat{S}_z$ commute with 
\begin{equation}
    \hat{\Pi}_{ij} = \ket{e_ig_j}\bra{g_ie_j} + \ket{g_ie_j}\bra{e_ig_j} + \ket{e_ie_j}\bra{e_ie_j} + \ket{g_ig_j}\bra{g_ig_j} .
\end{equation}
Therefore, the projection $P_{S,N_{\rm exc}-N/2}$ also
commutes with any permutation operator. Since any two
computational-basis states with $N_{\rm exc}$ excitations
are related by a permutation, the diagonal matrix element
$\langle N_{\rm exc}|P_{S,N_{\rm exc}-N/2}|N_{\rm exc}\rangle$
is independent of the positions of the excited emitters.
Taking the trace of the projection over the
$\binom{N}{N_{\rm exc}}$ computational-basis states
with $N_{\rm exc}$ excitations, and recalling that its
rank is $d_N(S)$, one obtains
\begin{align}
\left\|P_{S,N_{\rm exc}-N/2}|N_{\rm exc}\rangle\right\|^2
&= \langle N_{\rm exc}|P_{S,N_{\rm exc}-N/2}
|N_{\rm exc}\rangle \nonumber\\
&= \binom{N}{N_{\rm exc}}^{-1}d_N(S).
\end{align}
Thus, introducing the normalized vector
\begin{equation}
|\Psi^{(S,N_{\rm exc})}\rangle =
\frac{P_{S,N_{\rm exc}-N/2}|N_{\rm exc}\rangle}
{\left\|P_{S,N_{\rm exc}-N/2}|N_{\rm exc}\rangle\right\|},
\end{equation}
%
the projection can be expressed as 
\begin{equation}
    P_{S,\Nexc-N/2} \ket{\Nexc} = \left( \begin{matrix}
        N \\ \Nexc
    \end{matrix} \right)^{-\frac{1}{2}} \sqrt{d_N(S)} \ket{\Psi^{(S,\Nexc)}} ,
\end{equation}
leading to the result in Eq.~\eqref{eq:decomp}. Following spin-preserving dissipative dynamics \eqref{eq:ME_Dicke}, each component undergoes the decay process
\begin{equation}
    \ket{\Psi^{(S,\Nexc)}}\otimes\ket{\mathrm{vac}}_{\mathrm{f}} \to \ket{\Phi_0^{(S)}}\otimes\ket{\Nexc-N/2+S}_{\mathrm{f}} ,
\end{equation}
where $\ket{\Phi_0^{(S)}}$ is an eigenstate of $\hat{S}_z$ with $S_z=-S$, and the asymptotic state of the field, generally time-dependent, contains $\Nexc-N/2+S$ photons. Hence, the density matrix reads as in Eq.~\eqref{eq:rho_inf}.

The energy of the asymptotic state 
\begin{equation}
    E_N^{\infty}(\Nexc) = \Tr \left[ \hat{H}_0 \hat{\rho}_{\infty}(\Nexc) \right]
\end{equation}
can be easily evaluated by considering that states $\ket{\Phi_0^{(S)}}$ are eigenstates of $\hat{H}_0$ with eigenvalue $N/2-S$, yielding, in units of $\hbar\omega_0$,
\begin{align}\label{eq:asymp_energy1}
E_N^\infty(N_{\rm exc})
&= \binom{N}{N_{\rm exc}}^{-1}
\sum_{S=|N/2-N_{\rm exc}|}^{N/2}
\left(\frac{N}{2}-S\right)d_N(S)
\nonumber\\
&= m(N_{\rm exc})
-\binom{N}{N_{\rm exc}}^{-1}
\sum_{r=0}^{m(N_{\rm exc})-1}\binom{N}{r},
\end{align}
with $m(N_{\rm exc})$ defined in Eq.~\eqref{eq:mNexc}.
The second equality follows from Eq.~\eqref{eq:dNS-def}, which can
be rewritten as
\begin{equation}
d_N\left(\frac{N}{2}-r\right)
=\binom{N}{r}-\binom{N}{r-1},
\label{eq:multiplicity}
\end{equation}
and by summation by parts.
%
The computation of ergotropy is completed by the passive-state contribution
\begin{equation}\label{eq:asymp_energy}
    E_{p,N}^{\infty}(\Nexc) = \min_{\hat{U}} \Tr \left[ \hat{H}_0 \hat{U} \hat{\rho}_{\infty}(\Nexc) \hat{U}^{\dagger} \right] ,
\end{equation}
where minimization runs over all the unitary operators on the emitters' Hilbert space. The evaluation of this term is particularly simple in this case, where $[\hat{H}_0 , \hat{\rho}_{\infty}(\Nexc)]=0$: considering the eigenvalues $\lambda_1\geq\lambda_2\geq\dots$ of the density matrix in descending order, and the eigenvalues $\varepsilon_1\leq\varepsilon_2\leq\dots$ of the Hamiltonian in ascending order, including degeneracies, the passive-state energy reads $\sum_j\lambda_j\varepsilon_j$. Since the density matrix $ \hat{\rho}_{\infty}(\Nexc)$ has $m(\Nexc)+1\leq N/2+1$ nonvanishing eigenvalues, while the lowest-energy states of $\hat{H}_0$ are the ground state and $N$-degenerate one-excitation state, the passive-state energy reads, in units of $\hbar\omega_0$,
\begin{equation}
\label{eq:passive-state-en}
    E_{p,N}^{\infty}(\Nexc) = 1 -  \max_{|N/2-\Nexc| \leq S \leq N/2} \left( \begin{matrix} N \\ \Nexc \end{matrix} \right)^{-1} d_N(S) ,
\end{equation}
which, combined with the result \eqref{eq:asymp_energy1}, provides the ergotropy $\mathcal{E}_N^{\infty}(\Nexc) = E_N^{\infty}(\Nexc) - E_{p,N}^{\infty}(\Nexc)$ reported in Eq.~\eqref{eq:ergotropy_Markovian} of the main text.

Finally, we prove that the asymptotic ergotropy is
a monotonically increasing function of $m(N_{\rm exc})$,
and is therefore maximal at half charge.
Let $m=m(N_{\rm exc})$ and $r=N/2-S$. By using
Eq.~\eqref{eq:multiplicity}, the nonzero eigenvalues of the asymptotic
density matrix~\eqref{eq:rho_inf} can be written as
\begin{equation}
p_r^{(m)}=
\frac{\binom{N}{r}-\binom{N}{r-1}}{\binom{N}{m}},
\qquad r=0,\ldots,m.
\end{equation}
We denote by
\begin{equation}
E_m=\sum_{r=0}^{m}r\,p_r^{(m)},
\qquad
L_m=\max_{0\leq r\leq m}p_r^{(m)}
\end{equation}
the asymptotic energy, in units of $\hbar\omega_0$,
and the largest eigenvalue of the asymptotic density
matrix, respectively.
According to Eq.~\eqref{eq:passive-state-en}, the asymptotic ergotropy
is thus given by
\begin{equation}
\mathcal{E}_m=E_m-1+L_m.
\end{equation}
The eigenvalues associated with two consecutive
values of $m$ satisfy
\begin{equation}
p_r^{(m)}=
\begin{cases}
(1-q_m)p_r^{(m-1)}, & 0\leq r\leq m-1,\\
q_m, & r=m,
\end{cases}
\end{equation}
where,  for $1\leq m\leq N/2$, 
\begin{equation}
q_m=1-\frac{\binom{N}{m-1}}{\binom{N}{m}}
=\frac{N-2m+1}{N-m+1}>0.
\end{equation}
Consequently,
\begin{align}
E_m&=(1-q_m)E_{m-1}+mq_m,
\nonumber\\
L_m&=\max\{(1-q_m)L_{m-1},q_m\}.
\end{align}
Using $L_m\geq(1-q_m)L_{m-1}$, we obtain
\begin{align}
\mathcal{E}_m-\mathcal{E}_{m-1}
&=E_m-E_{m-1}+L_m-L_{m-1}\nonumber\\
&\geq q_m(m-E_{m-1}-L_{m-1})\nonumber\\
&\geq q_m(1-L_{m-1})\geq 0,
\end{align}
where we have used $E_{m-1}\leq m-1$ and
$L_{m-1}\leq 1$.
For $m\geq2$, the inequality is strict, since
$L_{m-1}<1$.
Moreover, for $m=1$, one has
$\mathcal{E}_1-\mathcal{E}_0=1-2/N$,
which is strictly positive for $N>2$.
Therefore, the asymptotic ergotropy is strictly
increasing with $m$ for $N>2$.
From the definition~\eqref{eq:mNexc} of $m(N_{\rm exc})$,
we conclude that, for even $N\geq4$, the asymptotic
ergotropy is uniquely maximized at half charge,
$N_{\rm exc}=N/2$.

We can also prove that the relative asymptotic ergotropy
is maximal for a single initial excitation.
From Eq.~\eqref{eq:asymp_energy1}, for $1\leq m\leq N/2$, we have
\begin{equation}
m-E_m=
\binom{N}{m}^{-1}\sum_{r=0}^{m-1}\binom{N}{r}
\geq 1-q_m.
\end{equation}
Moreover, since $p_m^{(m)}=q_m$ and
$\sum_{r=0}^{m-1}p_r^{(m)}=1-q_m$, one has
\begin{equation}
L_m\leq\max\{q_m,1-q_m\}.
\end{equation}
Thus, we get
\begin{align}
m-\mathcal{E}_m
&=m-E_m+1-L_m\nonumber\\
&\geq 1-q_m+\min\{q_m,1-q_m\}\nonumber\\
&=\min\{1,2(1-q_m)\}
\geq \frac{2m}{N}.
\end{align}
Since $m(N_{\rm exc})\leq N_{\rm exc}$, we conclude that
\begin{equation}
\frac{\mathcal{E}_N^\infty(N_{\rm exc})}{N_{\rm exc}}
\leq 1-\frac{2}{N}
=\mathcal{E}_N^\infty(1),
\end{equation}
for $1\leq N_{\rm exc}\leq N$, where the last equality
follows from Eq.~\eqref{eq:EN(1)}.
Hence, the relative asymptotic ergotropy is maximal
for $N_{\rm exc}=1$.
For $N>2$, this maximum is unique, since the bound
on $m-E_m$ is strict for $m\geq2$, while
$m<N_{\rm exc}$ for overcharged configurations.

\section{Details of MPS simulations}\label{Appendix:MPS_simulations}

\subsection{MPS model}\label{appendix:MPS}
To simulate the non-Markovian dynamics of the emitters-waveguide system, we employ a collisional matrix-product state (MPS) framework~\cite{PhysRevLett.116.093601, magnifico2025non, capurso_superradiant_2026}. As detailed in Ref.~\cite{capurso_superradiant_2026}, in order to model the state of the full system as a proper MPS, the continuous waveguide field modes are discretized into temporal bins, called \textit{collision units}, of duration $\Delta t$, chosen in such a way that, denoting $d$ the mutual distance between the emitters and $v_g$ the group velocity, the photonic propagation delay $\tau = d/v_g$ corresponds to an integer number $\ell$ of time bins, that is $\ell = \tau/\Delta t$. 
The identical $N$ emitters are mapped into $N/2$ MPS sites $S_j$ ($j = 1, \dots, N/2$), separated by $\ell$ nodes and each representing an emitter pair, $\{j, N-(j-1)\}$. All other MPS nodes encode the left- and right-propagating collision units. The local dimension of each MPS site is set to $4$. This choice follows from the fact that the emitter sites encode the state of two qubits, whereas the photonic sites host one left- and one right-collision unit, each accommodating $m=1$ photonic excitation at most. Indeed, assuming $\Delta t$ sufficiently small, the probability of having multiple excitations per photonic bin, scaling as $(\Delta t)^m$, becomes negligible for $m \ge 2$~\cite{PhysRevX.14.031043}.

We define quantum noise increment operators, which annihilate an excitation in the $n$-th discrete-time field mode (\textit{collision unit}) propagating in the direction $D$ , with $n$ an integer, as $\hat B_{n,D} = (\Delta t)^{-1/2} \int_{n \Delta t}^{(n+1)\Delta t} \mathrm{d}t'\, \hat b_{D}(t')$. Thus, at the first order in $\gamma\Delta t$, the coarse-grained evolution of the system is given by the dynamical map
\begin{equation}\label{eq:collision_Un}
    \ket{\Psi(t_{n+1})} = \exp\left( -i  \sum_j \hat O_{j}(t_n)  \right) \ket{\Psi(t_{n})} ,
\end{equation}
with $t_n = n\Delta t$ and
\begin{align} \label{eq:longrange}
    \hat O_{j}(t_n)&=\sqrt{\frac{\gamma \Delta t}{2}} \hat\sigma_{j} \left[e^{-i \phi_j} \hat B^{\dagger}_{n-s_j,R}+ e^{i \phi_j} \hat B^{\dagger}_{n+s_j, L}\right]+ \mathrm{H.c.} ,
\end{align}
where $s_j=(j-1)\tau/\Delta t$.
The evolution is carried out by iteratively applying the dynamical map in Eq.~\eqref{eq:collision_Un} to the MPS representing the state of the joint emitter-waveguide system. This can be efficiently done by decomposing the dynamical map into commuting three-body unitary operators $\hat{U}_{n,j}$~\cite{capurso_superradiant_2026}, each acting on an emitter site $S_j$ and the two photonic bins that interact with $S_j$ at the time step $n$. To locally apply each $\hat{U}_{n,j}$, the photonic nodes interacting with $S_j$ are preliminarily brought to its adjacent positions through a series of $\mathrm{SWAP}$ gates. At each time step, after applying each unitary gate $\hat{U}_{n,j}$, the MPS structure is restored via singular value decomposition (SVD), followed by inverse $\mathrm{SWAP}$ operations to bring the MPS nodes involved in the interaction to their original position~\cite{capurso_superradiant_2026}. The procedure described above is repeated up to a number of steps $n \gg 1$, since we are interested in the asymptotic dynamics, when the ergotropy storage in our quantum battery model becomes stable. Numerical simulations were performed on the ReCaS computing cluster~\cite{ReCaS}.

\begin{figure}[t]
    \centering
    \includegraphics[width=0.48\textwidth]{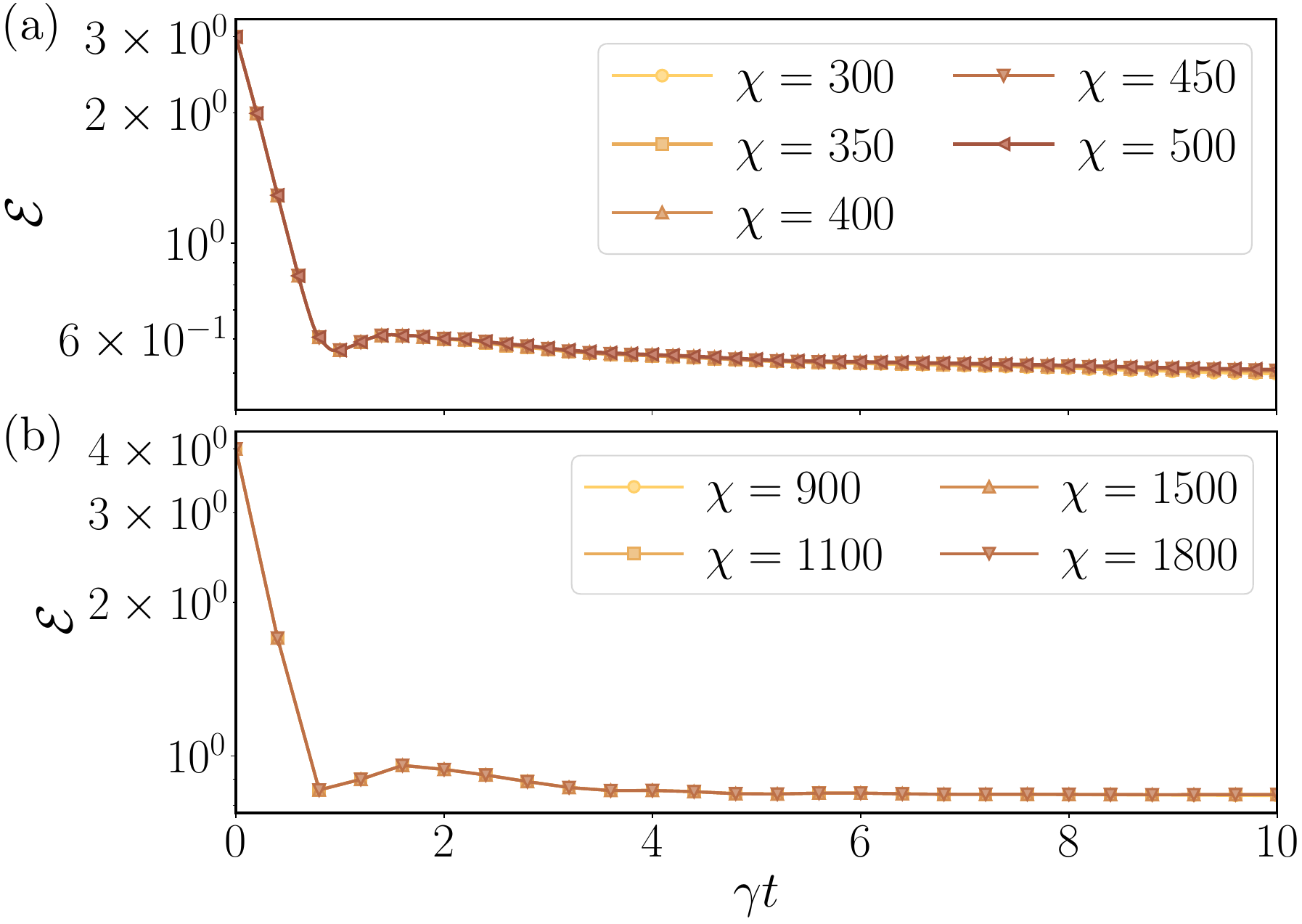}
    \caption{Test of numerical convergence on the behavior of the absolute ergotropy stored in an $N$-emitter array when varying the maximum bond dimension value $\chi$ in the simulation, at fixed number of emitters $N$ and delay parameter $\eta$; respectively (a) $N=6$, $\eta=0.3$, and (b) $N=8$, $\eta=0.28$. The ergotropy time evolution is reported on a semilogarithmic scale in both panels. } 
    \label{fig:fig_convergence}
\end{figure}

\subsection{Ergotropy evaluation}\label{sec:ergotropy_evaluation}
To evaluate the ergotropy $\mathcal{E}_N(\hat{\rho})$ stored in the quantum battery at a given time $t_n = n\Delta t$ of the evolution, it is first necessary to evaluate the battery quantum state at $t_n$.
To this end, we extract the reduced density operator $\hat{\rho}(t_n)$ of the $N$-emitter array by tracing out all photonic degrees of freedom.
In the MPS representation, this is implemented as follows~\cite{capurso_superradiant_2026}:
\begin{enumerate}
    \item A sequence of $\mathrm{SWAP}$ gates is applied to bring all $N/2$ emitter nodes $\{S_j\}$ next to each other within the MPS chain.
    \item The emitter block is isolated from the photonic bins, yielding a reduced $N/2$-site MPS, representing the emitter state.
    \item The physical and virtual indices of this reduced tensor network are contracted with those of its Hermitian conjugate (adjoint MPS), performing an exact partial trace over the field modes.
    \item The resulting rank-$N$ tensor is reshaped into a $2^N \times 2^N$ matrix representing $\hat{\rho}(t_n)$.
\end{enumerate}
Then, from the battery reduced density matrix and its free Hamiltonian $\hat{H}_0$~\eqref{eq:H0}, we compute the ergotropy $\mathcal{E}_N(\hat{\rho})$ by means of cyclic unitary operations~\cite{Allahverdyan_2004}. 
Numerically, the ergotropy is evaluated as the difference between the instantaneous internal energy of the $N$-emitter array, that is $E_N = \Tr[\hat{\rho} \hat{H}_0]$, and the energy of its associated passive state, $E_{p,N}$. Specifically:
\begin{enumerate}
    \item We diagonalize $\hat{\rho}(t_n)$ to obtain its eigenvalues $\{\lambda_j\}_{j=1,\dots,2^N}$, sorted in non-increasing order ($\lambda_1 \ge \lambda_2 \ge \dots \ge \lambda_{2^N}$).
    \item We sort the eigenenergies $\{\varepsilon_j\}_{j=1,\dots,2^N}$ of the free Hamiltonian $\hat{H}_0$, which is diagonal in the computational basis, in non-decreasing order ($\varepsilon_1 \le \varepsilon_2 \le \dots \le \varepsilon_{2^N}$).
    \item The passive energy is obtained by pairing the largest populations with the lowest energy levels~\cite{Allahverdyan_2004}, 
    \begin{equation}
        E_{p,N} = \sum_{j=1}^{2^N} \lambda_j \varepsilon_j.
    \end{equation}
\end{enumerate}
Finally, since the ergotropy is nonnegative by definition, it is determined as
\begin{equation}
    \mathcal{E}_N(\hat{\rho}) = \max\Bigl(0,\, \Tr[\hat{\rho}(t_n)\hat{H}_0] - E_{p,N}(t_n)\Bigr)
\end{equation}
to discard spurious negative values at the level of numerical precision.

\subsection{Numerical convergence}
The accuracy of the MPS simulations is controlled by the maximum bond dimension $\chi$, which limits the entanglement between the emitters and the photonic collision units that can be represented during the evolution. We therefore assess the convergence of the ergotropy $\mathcal{E}$ with respect to $\chi$, as reported in Fig.~\ref{fig:fig_convergence} (semilogarithmic scale). For the most computationally demanding cases, corresponding to the larger arrays, bond dimensions of up to $\chi=500$ and $\chi=1800$ are employed for $N=6$ (Fig.~\ref{fig:fig_convergence}(a)) and $N=8$ (Fig.~\ref{fig:fig_convergence}(b)), respectively. For $N=8$, since the computational cost of retrieving the reduced density matrix of the emitters grows with $N$ (see Sec.~\ref{sec:ergotropy_evaluation}), we evaluate the ergotropy only every $10$ time steps, which is sufficient to resolve its convergence and asymptotic value. The dimensionless coarse-graining step $\gamma \Delta t$ is chosen to be in range $0.02$--$0.04$ across all simulations. Within this range, the set coarse-graining value is small enough to ensure accurate results, as confirmed by the agreement of the numerical asymptotic ergotropy with the analytical values in the limit $\eta \to 0$.

\begin{figure}[t]
    \centering
    \includegraphics[width=0.48\textwidth]{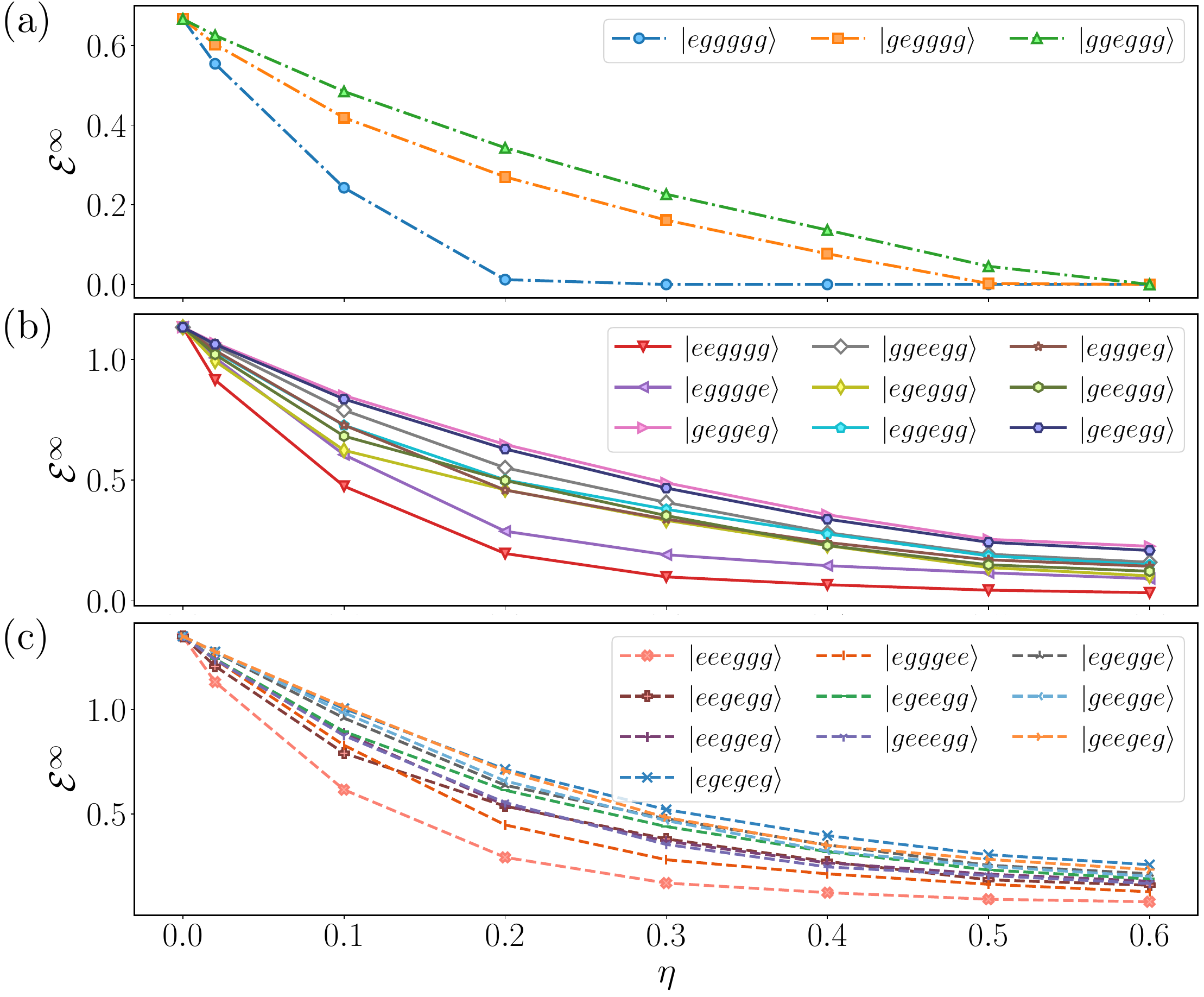}
    \caption{Absolute asymptotic ergotropy stored in a $6$-emitter array, coupled to an infinite waveguide, as a function of the non-Markovian parameter $\eta$, for different initial configurations of the quantum battery, with (a) $\Nexc=1$, (b) $\Nexc=2$ and (c) $\Nexc=3$, respectively. The asymptotic ergotropy is evaluated at a time $t=10\gamma^{-1}$ of the evolution.}
    \label{fig:asymp_erg_6_all}
\end{figure}

\section{Additional results}\label{appendix:additional_data}
In order to investigate the performance of a $6$-emitter array as a quantum battery, we consider all possible initial configurations $|\Nexc\rangle$ distinct up to reflection, with $\Nexc=1,2,3$, following the symmetry considerations discussed in the main text. The related results obtained for the stored asymptotic ergotropy $\mathcal{E}_6(\hat{\rho})$ are displayed in Fig.~\ref{fig:asymp_erg_6_all}, from which we can draw conclusions analogous to those discussed in the main text for a $4$-emitter battery (see Fig.~\ref{fig:asymp_erg_4}). Indeed, Fig.~\ref{fig:asymp_erg_6_all} shows that non-Markovian effects reduce the absolute usable energy that can be stored in the battery, regardless of its initial state. 
Furthermore, it is also possible to observe that, across the excitation sectors taken into account, some battery initializations enhance the ergotropy asymptotically retained in the emitter array. In particular, the most effective initial configurations in ergotropy storage are  $|ggeggg\rangle$, $|geggeg\rangle$ and  $|egegeg\rangle$ for $\Nexc=1,2,3$, as respectively shown in Figs.~\ref{fig:asymp_erg_6_all}(a),~\ref{fig:asymp_erg_6_all}(b),~\ref{fig:asymp_erg_6_all}(c).
The resulting ergotropy behaviors are compared in Fig.~\ref{fig:asymp_erg_6}, commented in the main text.

\end{document}